\documentclass[journal]{IEEEtran}
\usepackage{amsmath,amsfonts}
\usepackage{algorithmic}
\usepackage{algorithm}
\usepackage{array}
\usepackage[caption=false,font=normalsize,labelfont=sf,textfont=sf]{subfig}
\usepackage{textcomp}
\usepackage{stfloats}
\usepackage{url}
\usepackage{verbatim}
\usepackage{graphicx}
\usepackage{cite}

\newcommand{\system}{\textsc{PrecIsing}}
\title{Precision-Aware Training of Binary-Weight Classifiers on Coupled-Oscillator Ising Chips}
\author{Ruihong~Yin,~\IEEEmembership{Student~Member,~IEEE,}
and~Chris~H.~Kim,~\IEEEmembership{Fellow,~IEEE}%
\thanks{This work has been submitted to the IEEE for possible publication. Copyright may be transferred without notice, after which this version may no longer be accessible.}%
\thanks{This work was supported in part by the DARPA Quantum-Inspired Classical Computing (QuICC) program under AFRL Contract FA8750-22-C-1034 and in part by NSF under Grants 2230963 and 2142248.}%
\thanks{The authors are with the University of Minnesota, Minneapolis, MN 55455 USA (e-mail: yin00473@umn.edu; chriskim@umn.edu). \emph{(Corresponding author: Chris H. Kim.)}}%
\thanks{The Ising chip used in this work was previously reported in C.~H.~Kim \emph{et al.}, ``A five-core CMOS-based Ising computing chip,'' \emph{Nature Electronics}, vol.~9, pp.~1366--1375, 2026. This paper adds on-board training of binary-weight classifiers, stochastic coefficient rounding with ensemble voting, and an FPGA objective-preparation pipeline.}}
\begin{document}
\maketitle
\begin{abstract}
Coupled-oscillator Ising chips have been developed as compact, low-power CMOS solvers for combinatorial optimization, yet their native quadratic energy over $\pm 1$ spins also maps directly to squared-error training of binary-weight models. Leveraging this equivalence, we present \system{}, an on-board training system pairing a TSMC 28~nm CMOS coupled-oscillator Ising chip with a field-programmable gate array (FPGA) to train 45-weight binary linear classifiers. The primary obstacle is coefficient precision: the chip accepts only 29 integer levels per coefficient, whereas data-derived correlations reach magnitudes in the hundreds, causing nearest rounding to collapse most couplings to $\pm 1$ and degrade accuracy. To overcome this limit, the FPGA draws random training subsets on board, computes feature correlations, and applies multiplier-free stochastic rounding so that each scaled coefficient is preserved in expectation; ensemble voting across models then reduces the variance introduced by rounding. On held-out images of two MNIST digit-pair tasks (3 vs.\ 5 and 4 vs.\ 9), 96 chip-trained models match software straight-through estimator (STE) training within 0.8 percentage points while training over 900$\times$ faster and with five orders of magnitude less energy than STE on a six-core CPU once pre-extracted features are loaded.

\end{abstract}
\begin{IEEEkeywords}
Binary-weight classifiers, coupled oscillators, field-programmable gate array (FPGA), Ising machines, low-precision training, stochastic rounding.
\end{IEEEkeywords}
\section{Introduction}

\IEEEPARstart{C}{ombinatorial} optimization problems such as max-cut, graph coloring, and satisfiability are NP-hard~\cite{lucas2014ising}, and their solution time on conventional computers grows rapidly with problem size. Ising machines solve them in a different way~\cite{mohseni2022ising}. They map a problem onto a network of spins, each taking the value $+1$ or $-1$, so that the cost becomes the \emph{Hamiltonian energy} of the network. Programmable \emph{couplings} connect pairs of spins, and a programmable \emph{local field} biases each spin toward $+1$ or $-1$. The spins then evolve physically toward a state of low Hamiltonian energy, which encodes the solution.

Ising machines have been built as quantum annealers with superconducting qubits~\cite{johnson2011quantum,mcgeoch2021advantage}, as coherent Ising machines with optical pulses~\cite{inagaki2016coherent,honjo2021cim}, and as CMOS circuits~\cite{yamaoka2016ising,yamamoto2021statica,kawamura2023amorphica,iimura2021annealing,afoakwa2021brim}. Quantum annealers need cryogenic cooling, and coherent Ising machines need long optical fiber loops, whereas CMOS chips run at room temperature on a standard circuit board. Among them, coupled-oscillator chips represent each spin by the phase of an oscillator~\cite{wang2019oim,moy2022ring,lo2023ising,cilasun2025cobi}. The chip used in this work solves a 45-spin problem in microseconds on each of its five cores, and each core draws only 0.024~W~\cite{kim2026cobifive}.

Such chips have mostly been applied to combinatorial optimization. The energy they minimize, however, is a quadratic function of the spins. They can therefore also minimize a training loss that is quadratic in parameters of $+1$ and $-1$, with each spin representing one parameter, and are thus usable for machine-learning training.

We take binary linear classifiers as an example. Their features and weights are $+1$ or $-1$, so inference needs no multiplications, but the weights are difficult to train. Gradient descent relies on small weight changes, and a weight that can only be $+1$ or $-1$ cannot change by a small amount. The standard workaround in software, the straight-through estimator (STE), applies the gradient updates to real-valued copies of the weights and uses only their signs in the model~\cite{bengio2013estimating,hubara2016binarized}. An Ising chip needs neither gradients nor real-valued copies, because it searches over $+1$ and $-1$ directly. Minimizing the squared error between the weighted feature sum and the labels is exactly an Ising problem~\cite{neven2008binary,neven2012qboost}. The couplings come from correlations between pairs of features, the fields come from correlations between features and labels, and the returned spins are the model weights. We call the fields and couplings together \emph{coefficients} and the set programmed for one chip solve an \emph{objective}.

The main obstacle is precision. Each correlation adds one product per training example, so with 512 examples, the couplings can reach 512 in magnitude, while the chip accepts only 29 integer levels per coefficient, in $[-14,14]$. After scaling, nearest rounding maps about 80\% of the MNIST couplings to $\pm1$ (Section~\ref{sec:scale}), and the chip can no longer tell which feature pairs matter more. The limited number of levels is deliberate because each additional level adds a stage to the circuit that couples each pair of oscillators~\cite{kim2026cobifive}. Nor is it specific to this chip. Other Ising hardware stores each coefficient in a few bits~\cite{yamamoto2021statica,kawamura2023amorphica,song2024edram}, and quantum annealers face the same loss of distinct weights~\cite{mcgeoch2021advantage,ohno2026coefficient}. Rather than asking for more precise chips, we present \system{}, an on-board platform showing that the existing precision is sufficient for training when the coefficients are rounded stochastically and the models vote.

\begin{figure}[!t]
\centering
\includegraphics[width=\columnwidth]{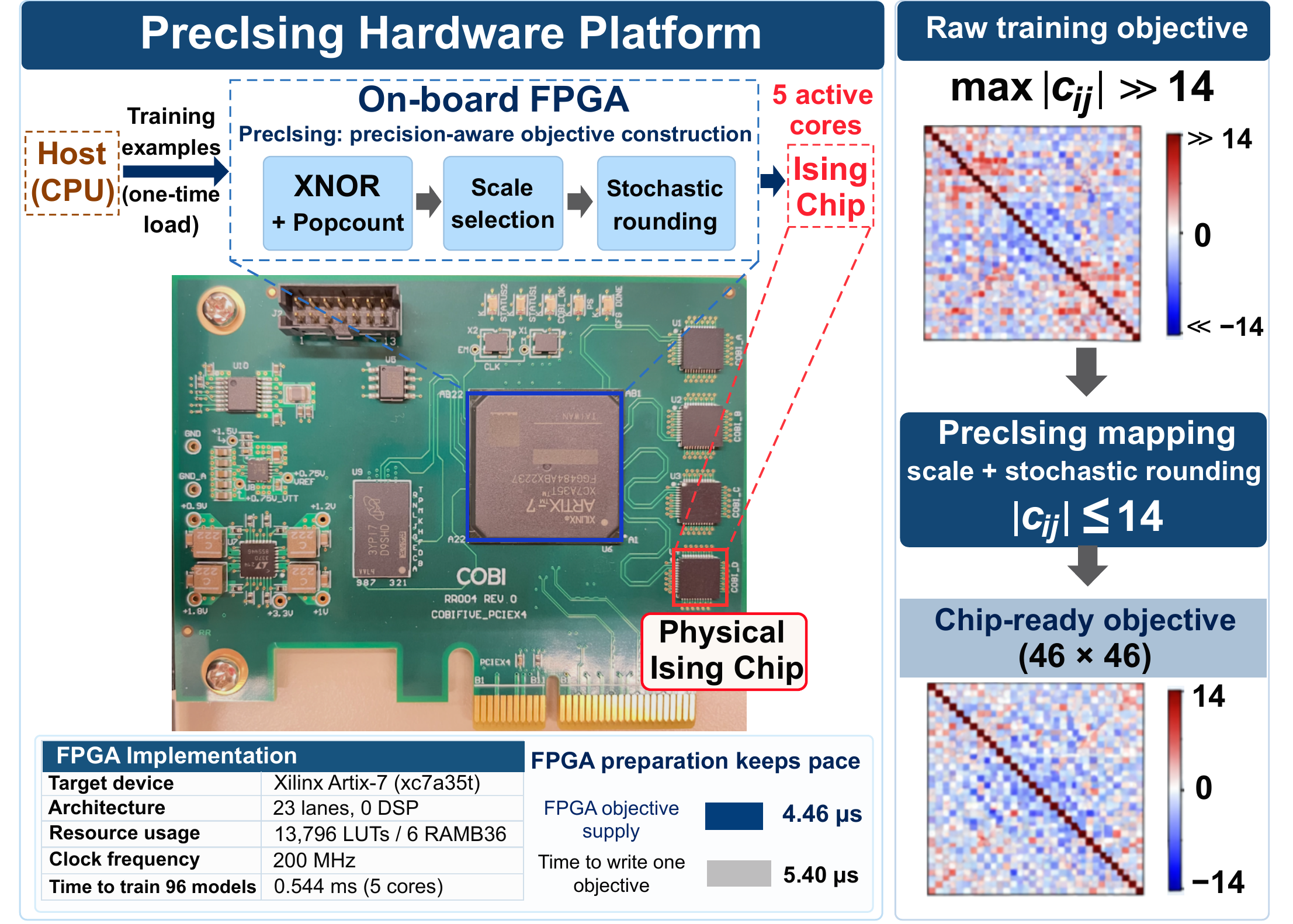}
\caption{\system{} platform. Left: A field-programmable gate array (FPGA) on the same board as the Ising chip prepares every objective. Right: one objective of 45 spins and a fixed reference spin, before and after scaling and stochastic rounding. FPGA resources are for the preparation pipeline; Section~\ref{sec:impl} gives the complete deployment.}
\label{fig:overview}
\end{figure}

Stochastic rounding rounds each scaled coefficient up or down with probabilities that preserve its value in expectation~\cite{gupta2015deep,zeng2026extractive} (Fig.~\ref{fig:overview}, right). Each model is also trained on a different random subset of the training set, and the models vote at inference~\cite{breiman1996bagging}. The rounding errors therefore differ from model to model, and voting reduces the variance that rounding introduces.

Every model thus needs its own objective, computed from a new subset and rounded anew, and the five cores of our chip accept a new objective every 5.4~$\mu$s. A host cannot keep up over the link to our board, which delivers one objective only every 8.14~$\mu$s, and preparing objectives on the CPU costs about 14$\times$ more energy than the whole board uses per model.

\system{} therefore prepares objectives on an FPGA on the same board as the chip. After the training set is loaded once, the FPGA samples each subset, computes its correlations, scales and rounds them using only shifts and additions, and sends the objective to one of the five cores, with no host involved during training (Fig.~\ref{fig:overview}, left). It prepares an objective every 4.46~$\mu$s, faster than the cores accept them, so preparation stays hidden behind chip execution.

On held-out MNIST images, 96 chip-trained models reach 95.1\% voting accuracy on 3 vs.\ 5 and 95.9\% on 4 vs.\ 9. This is within 0.8 points of STE, the standard way to train the same binary weights in software, given the same features, training subsets, and voting. The chip-trained models take 0.544~ms and 0.19~mJ of total board energy to train, over 900$\times$ faster and with five orders of magnitude less energy than STE on six CPU cores. These figures cover training the binary weights once pre-extracted features are loaded on board.

To our knowledge, \system{} is the first system to execute binary-weight classifier training end to end on a physical coupled-oscillator Ising chip without host intervention during training. Prior work on training with Ising machines targets quantum annealers~\cite{neven2008binary,neven2012qboost,sasdelli2021binary,laydevant2024training} and an optical coherent Ising machine~\cite{li2025ising}, and CMOS probabilistic-bit hardware has learned Boltzmann models~\cite{niazi2024training,jhonsa2025cmos}. Related FPGA--ASIC co-designs partition fixed, prestored optimization problems for the same class of chip~\cite{yin2026fpgaasic}, whereas prior stochastic rounding of Ising objectives is performed in host software for extractive text summarization~\cite{zeng2026extractive}. The contributions are:
\begin{itemize}
\item \textbf{Machine-learning training on a CMOS Ising chip.} A precision-limited coupled-oscillator chip trains binary classifiers to within 0.9 points of software STE across all four binary tasks (two from MNIST and two from Fashion-MNIST), with five orders of magnitude less energy.
\item \textbf{Recovering precision by rounding stochastically and voting.} With only 29 coefficient levels, stochastic rounding and voting improve accuracy over nearest rounding on all four binary tasks, and ablations show that the gain comes from the couplings.
\item \textbf{On-board objective preparation at the chip's full input rate.} An FPGA pipeline next to the chip builds one objective every 4.46~$\mu$s, faster than the chip's 5.4-$\mu$s write interval, with 13,796 LUTs and no DSP blocks. Training time is within 0.7\% of a simulated bound with unlimited objective supply.
\end{itemize}

\section{Background and Related Work}
\label{sec:background}
\begin{figure*}[t]
\centering
\includegraphics[width=\textwidth,trim=20bp 3bp 21bp 3bp,clip]{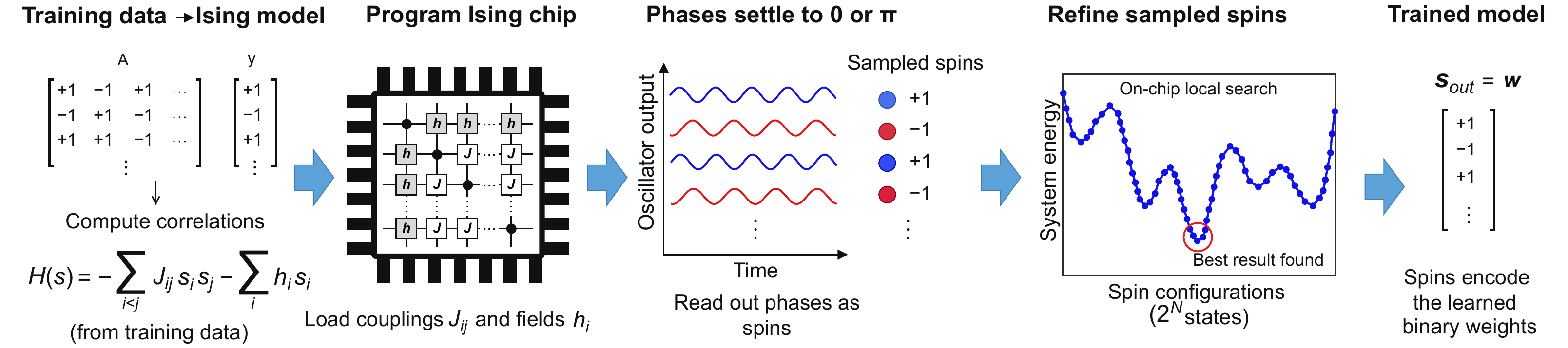}
\caption{Training with an Ising chip. Correlations in the training data determine the fields $h$ and couplings $J$, and the spins returned by the chip are the model weights.}
\label{fig:ising-training}
\end{figure*}

\subsection{A Binary Linear Learner and Its Ising Form}
\label{sec:learner}
An Ising chip minimizes the Hamiltonian energy
\begin{equation}
 H(\mathbf{s})=-\sum_i h_is_i-\sum_{i<j}J_{ij}s_is_j,\quad s_i\in\{-1,+1\},
 \label{eq:energy}
\end{equation}
where $h_i$ are \emph{local fields} and $J_{ij}$ ($i<j$) are pairwise \emph{couplings}, with each spin pair counted once in the sum. For $B$ examples with features $A\in\{-1,+1\}^{B\times d}$ and labels $y\in\{-1,+1\}^{B}$, binary-weight training minimizes the least-squares loss~\cite{neven2008binary,neven2012qboost}
\begin{equation}
 \begin{split}
 L(\mathbf{s})&=\frac{1}{B}\|A\mathbf{s}/m-y\|_2^2\\
 &=1+\frac{d}{m^2}+\frac{2}{Bm^2}H(\mathbf{s}),
 \end{split}
 \label{eq:loss}
\end{equation}
where $m>0$ is a tunable \emph{score scale}, $h=mA^\top y$, and $J_{ij}=-(A^\top A)_{ij}$ for $i<j$ (Fig.~\ref{fig:ising-training}). Because the raw weighted sum $A\mathbf{s}$ of $d$ binary features ranges over $[-d,d]$ while each label is only $\pm1$, dividing $A\mathbf{s}$ by $m$ brings the classifier score onto the label scale before computing the squared error. Each correlation sums $B$ values of $\pm1$, and $m$ scales the fields relative to the couplings: fields reward label agreement, whereas couplings penalize redundant feature contributions. Without a sufficiently large $m$, the squared loss overly penalizes large scores (couplings dominate); conversely, as $m\to\infty$, the optimum approaches the \emph{sign rule}, $\mathbf{s}=\mathrm{sign}(A^\top y)$, which ignores couplings altogether. Multiplying all coefficients by the same positive factor does not change the best solution, so this balance is set through $m$ before the coefficients are scaled to the chip's range.

\subsection{Fully Connected Ising Hardware and the Evaluation Platform}
\label{sec:chip}

The hardware uses a TSMC 28~nm coupled-oscillator Ising chip with five fully connected cores, each providing 45 free spins and one fixed reference spin~\cite{kim2026cobifive,cilasun2025cobi}. Every pair of spins in a core can be coupled, as a training objective requires. The board can hold four chips, but its FPGA has resources for only one preparation pipeline, so the measured results use the five cores of one chip. The reference spin $s_0=+1$ represents fields as couplings, since $-h_i s_i s_0=-h_i s_i$. The 45 model weights and this reference account for the $46\times46$ coefficient array. The phase of an oscillator encodes a spin. Each spin is a horizontal and a vertical ring oscillator joined at a diagonal cell of the array, so any two spins cross at two cells, whose values add up to their coupling. The cells on the reference spin's row and column hold the fields.

\begin{figure}[t]
\centering
\includegraphics[width=0.85\columnwidth]{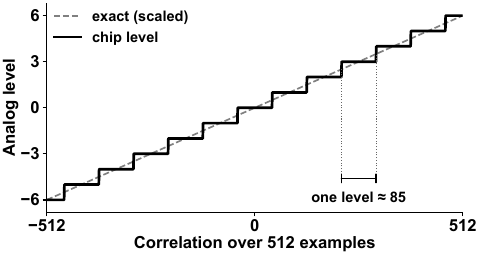}
\caption{Analog coupling levels of one spin pair, 13 in total.}
\label{fig:levels}
\end{figure}

The chip uses the programmed coefficients at two precisions~\cite{kim2026cobifive}. Each cell stores a 4-bit sign-magnitude value in $[-7,7]$, so a coupling takes one of 29 integer levels in $[-14,14]$. The oscillators do not use the least significant bit of the weight, so three coupling stages per cell are sufficient, and a coupling has 13 analog levels from $-6$ to $+6$ (Fig.~\ref{fig:levels}). Spread evenly over correlations that can reach $\pm512$, one such level would span about 85. Digital logic on the chip then works with all 29 levels. It reads the oscillator phases as a set of spins, flips one spin at a time, and keeps each flip that lowers the Hamiltonian energy until no single-spin flip lowers the energy further. The chip repeats this sampling and refinement and returns the best spins it finds (Fig.~\ref{fig:ising-training}).

In this two-stage solver, the analog array and the digital refinement play complementary roles for training objectives. Because the FPGA splits each coefficient evenly between the two directed cells of a spin pair (Section~\ref{sec:converter}), coefficients of magnitude 3 or more drive the analog oscillators directly, whereas fine couplings of magnitude 1 or 2 (at most magnitude 1 per cell after splitting, which drops to zero without the least significant bit) are resolved by the on-chip 29-level digital refinement. Across the binary tasks in Section~\ref{sec:evaluation}, all local fields fall in the analog-active range ($|q|\ge 3$) and guide fast oscillator settling, while the fine pairwise couplings ($|q|\le 2$) take effect during digital refinement; on ten-class Fashion-MNIST, 13\% of stochastically rounded couplings also reach $|q|\ge 3$ and engage the analog array directly.

\begin{figure*}[t]
\centering
\includegraphics[width=\textwidth]{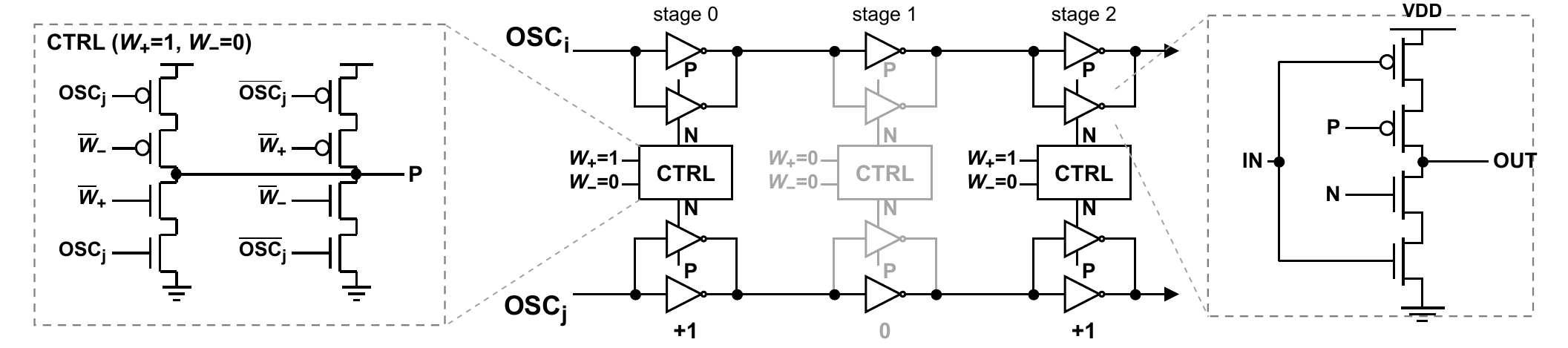}
\caption{One directed coupler cell with three stages at an analog weight of $W=+2$ (stored 4-bit cell weight $+4$ or $+5$ after dropping the least significant bit). Insets show the gate-P circuit of CTRL in stage~0 (left) and a coupling inverter (right). Numbers at the bottom give each stage's contribution.}
\label{fig:coupler}
\end{figure*}

The low precision is a deliberate design choice (Fig.~\ref{fig:coupler}). Each coupler is a cascade of identical unit stages, and each stage adds or subtracts one unit of coupling, so $N$ stages give the integer levels from $-N$ to $+N$~\cite{cilasun2025cobi}. In each stage, a CTRL block takes two enables $W_+$ and $W_-$ decoded from the sign bit and upper two magnitude bits of the stored 4-bit weight: $(W_+, W_-)=(1,0)$ selects $+1$, $(0,1)$ selects $-1$, and $(0,0)$ leaves the stage idle. The CTRL block drives a tri-state coupling inverter placed in parallel with an oscillator inverter using the other oscillator's signal. Positive coupling ($+1$) drives the inverter gates with that signal, and negative coupling ($-1$) drives them with its complement, speeding up or slowing down the oscillator path according to the other oscillator's phase. Idle stages clamp their gates to fixed voltages, with adjacent stages using opposite polarities to preserve the nominal path delay. Every additional level therefore adds a stage to every coupler in a fully connected array, where the number of couplers grows quadratically with the number of spins. Measurements on two test chips showed that three stages per cell instead of seven reduce the area of a core by 58\% without a noticeable loss in solution quality, so this chip uses three~\cite{kim2026cobifive}. More stages would therefore not remove the problem. They would add area to every coupler, while the correlations of a larger training subset would again exceed the added levels.

The FPGA and Ising chip reside on the same board. Binary-task training uses a 19-$\mu$s solve time, and readback takes approximately 1.7~$\mu$s. The five cores together consume objectives faster than one core does, so preparation needs to keep up with all of them. They share one write bus, which takes 5.4~$\mu$s to transfer an objective to the chip. This \emph{write interval} sets the fastest rate at which the chip can receive new objectives.

\textbf{Roles of the FPGA and the chip.} The FPGA handles everything that depends on the training data. It samples each model's training subset, computes the correlations, scales and rounds them, writes the resulting objective to an idle core, and matches the returned spins to their model. The chip only solves. Each core receives one objective, searches for a low-energy spin state, and returns its 45 spins, which are the model's weights. The host loads the training set once before training and reads back all trained weights after training ends.

\subsection{Related Work}
\label{sec:related}
\textbf{Precision of Ising hardware.} Other Ising chips represent coefficients with only a few bits. STATICA uses 5-bit coefficients~\cite{yamamoto2021statica}, Amorphica uses 8-bit couplings~\cite{kawamura2023amorphica}, an in-eDRAM design offers 15 coefficient levels~\cite{song2024edram}, and Iimura et al.\ use 4-bit couplings~\cite{iimura2021annealing}. On quantum annealers, scaling can make distinct problem weights indistinguishable within the precision of the control system~\cite{mcgeoch2021advantage}, and coefficient reduction has been proposed to limit the resulting errors~\cite{ohno2026coefficient}.

\textbf{Training with Ising machines.} Binary classifiers, binary neural networks, and layer-wise CNN training have been formulated as Ising problems for quantum annealers~\cite{neven2008binary,neven2012qboost,sasdelli2021binary,atallah2026layer}. Laydevant et al.\ use a D-Wave annealer as the neural network itself, with spins as neurons, and update its couplings by equilibrium propagation~\cite{laydevant2024training}. Li et al.\ train quantized networks with a coherent Ising machine as the optimizer and focus on convergence guarantees~\cite{li2025ising}. On CMOS hardware, a CMOS annealer accessed through a cloud service has trained support vector machines~\cite{fukuhara2024cmos}, sparse probabilistic-bit Ising machines on FPGAs have trained deep Boltzmann networks~\cite{niazi2024training}, and a CMOS probabilistic-bit chip has learned small Boltzmann distributions on chip~\cite{jhonsa2025cmos}. The early classifier studies solved their Ising problems in software~\cite{neven2008binary}, and the classification demonstrations on physical annealers used small tasks, such as eight examples from a tabular dataset~\cite{sasdelli2021binary} or 100 MNIST test images~\cite{laydevant2024training}. None of these trains on a coupled-oscillator chip, and none measures the training time and energy of the whole hardware system. \system{} measures on-board classifier training on a CMOS coupled-oscillator chip and handles its precision limit explicitly.

\textbf{Stochastic rounding and resampling.} Stochastic rounding preserves small values in expectation and has enabled low-precision neural-network training~\cite{gupta2015deep}. Zeng et al.\ apply it to Ising objectives for extractive summarization, rounding in host software before each solve~\cite{zeng2026extractive}. Bagging trains models on resampled data and combines them by voting~\cite{breiman1996bagging}. \system{} combines the two, so that each model receives an objective from a new subset with new rounding, and it moves this work onto an FPGA next to the chip. While \system{} generates the random bits for resampling and stochastic rounding with FPGA linear-feedback shift registers, a coupled-oscillator Ising chip can also serve as a physical entropy source for hybrid true random number generation when its couplings are disabled~\cite{xue2026trng}.

\textbf{FPGA support for Ising hardware.} FPGAs have directly implemented Ising solvers, such as simulated bifurcation~\cite{tatsumura2019fpga}, and FPGA accelerators for binarized networks target inference rather than training~\cite{umuroglu2017finn}. Multi-chip architectures increase Ising capacity~\cite{sharma2022multichip}. A prior FPGA--ASIC co-design for the same class of chip decomposes problems larger than one core and feeds subproblems to the hardware~\cite{yin2026fpgaasic}. Its coefficients come from a fixed input problem and are stored before the run. In \system{}, every objective is new. The FPGA builds it from a freshly sampled subset and rounds it before each solve, so the challenge is to prepare objectives fast enough, not to split a large problem.

\section{Training on a Precision-Limited Chip}
\label{sec:method}
Training one model on the chip takes three steps. A score scale sets the balance between fields and couplings, the coefficients are scaled and rounded to the chip's 29 levels, and the chip solves the resulting objective. This section first shows how nearest rounding loses the coupling information, then describes how stochastic rounding and voting recover it, and finally explains how fast objectives need to be prepared to keep the five cores busy.

\subsection{Scaling and the Loss of Coupling Information}
\label{sec:scale}
The score scale $m$ in \eqref{eq:loss} sets the relative strength of fields and couplings. Larger $m$ strengthens the fields. Because all coefficients are mapped into the same range $[-14,14]$, the largest field then sets the scale, and the couplings are left with fewer levels. Each rounding mode therefore chooses its own $m$ (candidates in Section~\ref{sec:setup}) by \emph{out-of-bag voting accuracy}, the accuracy on training examples left out of a model's subset. Only models whose subsets exclude a training example vote on its label, so the example is evaluated by models not trained on it. On MNIST, this selects $m=8$ for stochastic rounding and $m=4$ for nearest rounding.

Rounding each scaled coefficient to the nearest level shows the cost. On MNIST, at $m=4$, about 80\% of all coupling pairs round to $\pm1$ and about 5\% to $\pm2$. Most couplings remain nonzero, but their magnitudes occupy only two levels, so the chip can no longer tell strongly correlated feature pairs from weakly correlated ones. On Fashion-MNIST, nearest rounding at its selected $m=16$ is worse. It rounds 72\% and 84\% of the couplings on the two binary tasks to zero and the rest to $\pm1$.

\subsection{Stochastic Rounding and Voting}
\label{sec:rounding}
Both rounding modes share a multiplier-free scaling rule. Each raw coefficient $x$, a field $m(A^\top y)_i$ or a coupling $-(A^\top A)_{ij}$, is mapped into $[-14,14]$ as
\begin{equation}
 q(x)=\mathrm{round}\!\left(x\,\frac{\mathit{num}}{2^s}\right),
 \qquad \mathit{num}\in\{4,5,6,7\}.
 \label{eq:rounded}
\end{equation}
Given the peak raw magnitude $M=\max|x|$, the FPGA picks the largest ratio $\mathit{num}/2^s$ satisfying $M\,\mathit{num}/2^s<14.5$ (checked in integer arithmetic as $2M\,\mathit{num}<29\cdot2^s$; bounds in Table~\ref{tab:arch-params}), so all scaled values round into $[-14,14]$.

The four numerators $\{4,5,6,7\}$ act as a normalized 3-bit mantissa (binary 100 to 111) between adjacent powers of two: because $8/2^s = 4/2^{s-1}$, four values cover every scale without gaps. Power-of-two scaling alone can leave up to half of the chip's levels unused, whereas $\{4,5,6,7\}$ caps the step between neighboring ratios at $5/4$, guaranteeing at least 80\% of the 14.5 full-scale limit. Because $4x$, $5x=4x+x$, $6x=4x+2x$, and $7x=8x-x$ need only bit shifts and at most one addition or subtraction, scaling requires no hardware multipliers.

Nearest rounding breaks half-integer ties away from zero. Stochastic rounding instead rounds $|x|\,\mathit{num}/2^s$ up with probability equal to its fractional part and down otherwise, restores the sign, and saturates any magnitude above 14 (affecting at most 1\% of MNIST fields). Each scaled coefficient is thus preserved in expectation without bias.

Because a single stochastically rounded objective remains coarse, \system{} trains an ensemble of models on distinct random training subsets, each receiving independent rounding draws, and combines them by voting (bagging~\cite{breiman1996bagging}). Although the mapping from Ising coefficients to minimum-energy spins is nonlinear, keeping coefficients unbiased in expectation ensures that rounding perturbations vary across models, and ensemble voting averages out the resulting variance (Section~\ref{sec:worth}).

\subsection{Keeping Up with the Chip}
\label{sec:bottleneck}
Because every model needs its own objective, the chip consumes objectives as fast as it trains models. The five cores solve concurrently and share one write bus that accepts a new objective every 5.4~$\mu$s. Preparation needs to deliver objectives at least this often, or the cores wait. Faster solves, more cores, or more chips would raise the rate at which objectives are needed.

Where preparation runs therefore matters. If a host prepares objectives, each one also crosses the link to the board, and on our board, the link delivers one only every 8.14~$\mu$s (Section~\ref{sec:board}). A faster link would shorten this delay, but every model would still need its own objective sent over the link. One objective, at 8,464 bits, is about as large as 180 training examples of 46 bits each, while the training set itself needs to be sent only once. The gap also widens with model size because an objective grows quadratically with the number of weights and an example grows only linearly. Preparing objectives next to the chip keeps the link out of training once the data are loaded, and it avoids running a CPU whose preparation energy alone exceeds that of the whole board.

Most of the work is computing feature correlations. Each subset needs $d(d-1)/2$ pairwise correlations over $B$ examples, a count that grows quadratically with the number of weights $d$. In ten-class training, each class has its own one-vs-rest objective, and all ten objectives from the same subset share these correlations. Only the fields change with the class. Stochastic rounding, however, is redone for every objective.

No objective depends on the result of an earlier solve, because each comes from its own subset. Preparing the next objective can therefore overlap writing, solving, and reading back earlier ones. The FPGA design in Section~\ref{sec:architecture} uses this independence. It samples subsets from the training set held in its memory, computes correlations in parallel lanes, and buffers requests so that preparation continues while the cores solve.

\section{\system{} Architecture}
\label{sec:architecture}
\begin{figure*}[t]
\centering
\includegraphics[width=\textwidth]{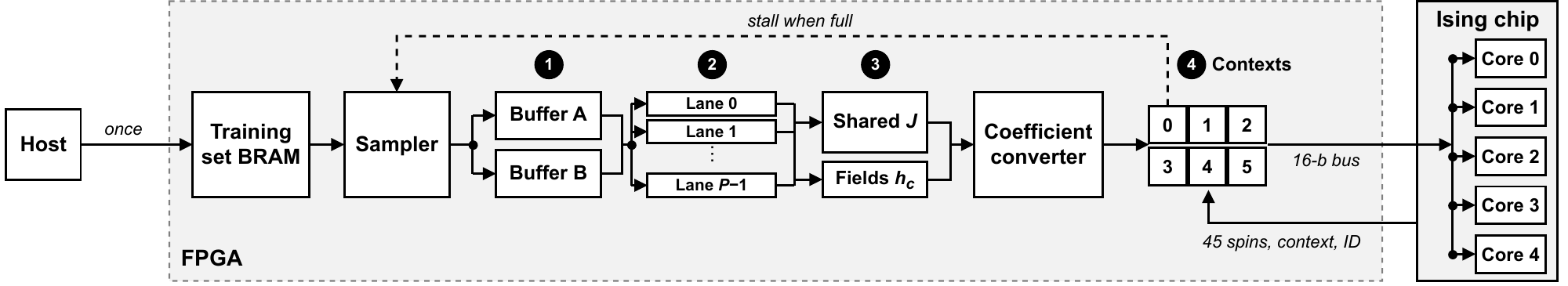}
\caption{Architecture of \system{}. Numbers mark (1) double buffering, (2) parallel correlation lanes, (3) couplings shared across classes, and (4) request contexts.}
\label{fig:arch-flow}
\end{figure*}

The architecture has one goal: to have a new objective ready before the chip's write bus is free again, using a small FPGA. Fig.~\ref{fig:arch-flow} shows its blocks, and Table~\ref{tab:arch-params} summarizes the key hardware parameters. The sampler draws a subset from the on-board training set, the correlation lanes and coefficient converter map it into chip levels, and a request context tracks the objective until a core returns its spins. Four design choices meet the chip's rate: (1) double buffering hides example loading, (2) parallel lanes accelerate correlation accumulation, (3) class objectives from the same subset share their couplings, and (4) request contexts overlap preparation with solving. Multi-chip boards replicate this pipeline once per chip.

\begin{table}[t]
\centering
\caption{Key Hardware Parameters of the \system{} Pipeline}
\label{tab:arch-params}
\small\setlength{\tabcolsep}{3pt}
\setlength{\extrarowheight}{2pt}
\begin{tabular}{@{}ll@{}}
\hline
Block & Implementation parameters\\
\hline
Clock & 200~MHz (0.235~$\mu$s internal; 5.4~$\mu$s chip bus)\\
Sampler & In-place random shuffle, 24-bit LFSR (1 ex./cycle)\\
Contexts & 6 slots (4-bit index, 8-bit request ID)\\
Col.\ buffers & Double-buffered, $(45+K)\times64$~bits (even $b\le64$)\\
Corr.\ lanes & 64-bit XNOR-popcount, 12-bit signed acc.\\
Converter & 4-stage shift-add, 63-bit LFSR ($x^{63}{+}x{+}1$), $s\le12$\\
Chip output & $46\times46$ 4-bit sign-magnitude cells in $[-7,7]$\\
\hline
\end{tabular}
\par\vspace{4pt}\parbox{\columnwidth}{\footnotesize Internal transfer uses a 46-row ready/valid interface; the chip uses a 16-bit write bus. Stochastic mode supports shifts up to $s\le12$ (tested shifts 9--11; peak magnitude $M\le 14{,}847$) using parallel 63-bit LFSRs seeded $2^{54}$ steps apart, each stepped 36 cycles per row to supply three independent 12-bit random words. Sampler uniformity error is $<6.2\times10^{-5}$.}
\end{table}

\subsection{Sampling and Request Contexts}
\label{sec:overview}
\textbf{Sampling.} The training set is stored in FPGA block RAM (BRAM), grouped by class. To draw a random subset without duplicates, the sampler keeps a list of example addresses per class: at each step, it uses a 24-bit linear-feedback shift register (LFSR) to pick one remaining address at random without hardware division, swaps it out of the remaining pool, and emits it. Two dual-port tables (for even and odd classes) interleave reads and swaps to emit one example per cycle.

\begin{figure}[t]
\centering
\includegraphics[width=\columnwidth]{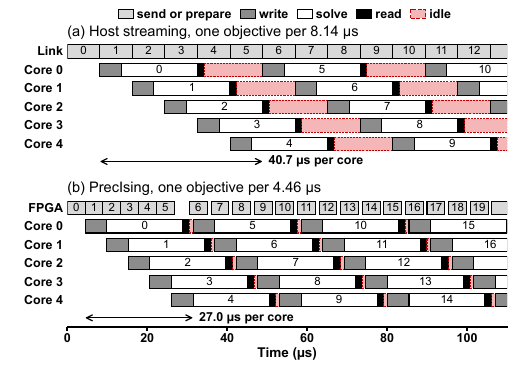}
\caption{Five-core schedules computed from measured stage times. Numbers identify objectives. (a) With host streaming, the cores wait for the link. (b) With \system{}, they are fed back to back.}
\label{fig:timeline}
\end{figure}

\textbf{Request contexts.} Each objective holds one of six request contexts from sampling until its spins return, allowing five objectives to execute on the five cores while a sixth is prepared. When all six contexts are occupied, backpressure pauses sampling until a result arrives. Because on-board preparation outpaces the write bus, the five cores run back to back (92\% utilization vs.\ 62\% under host streaming in Fig.~\ref{fig:timeline}b).

\textbf{Writing and matching results.} Each completed objective streams out as 46 rows of 4-bit coefficients tagged with its context index and request ID (Table~\ref{tab:arch-params}) and transfers over the chip's write bus to an idle core. When spins return, the FPGA matches both context and ID so that results can arrive in any order, discarding and flagging any unmatched response without altering active contexts.

\subsection{Correlation Lanes}
\label{sec:builder}
\begin{figure*}[t]
\centering
\includegraphics[width=\textwidth]{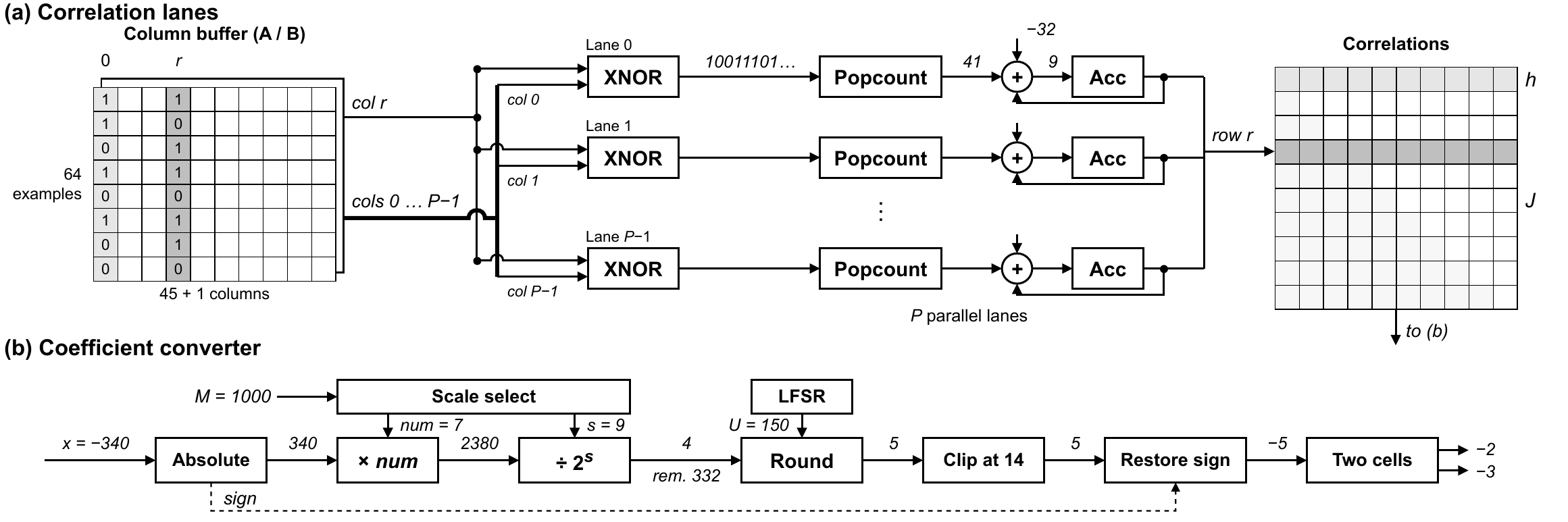}
\caption{(a) Correlation lanes. Each lane correlates column $r$ with its own column. (b) Coefficient converter, with $x=-340$ scaled and stochastically rounded to $-5$.}
\label{fig:lanes}
\end{figure*}

The $d(d-1)/2$ pairwise feature correlations of a subset are independent, so $P$ parallel lanes evaluate them using 64-bit XNOR-popcount units (Fig.~\ref{fig:lanes}a). Encoding $+1$ as 1 and $-1$ as 0, the correlation of two columns over $b$ examples is $2a-b$, where $a$ is the XNOR agreement count.

\textbf{Column buffers.} Examples stream in one per cycle, grouped into chunks of up to 64 examples stored by column (45 features plus $K$ labels, with $K=1$ for binary training). Incoming bits shift into the active buffer while the first example of each chunk clears lower unused bits to zero. Double buffering overlaps loading the next chunk with computing correlations on the current chunk.

\textbf{Broadcast and accumulation.} For each row $r$, column $r$ broadcasts to all lanes, where each lane pairs it with its own column. In a full 64-example chunk, subtracting 32 from the XNOR popcount $a$ gives half the correlation, $a-32=(2a-64)/2$ (Fig.~\ref{fig:lanes}a). In a partial chunk of $b$ examples (even $b\le64$), the $64-b$ zero-padded bits always match under XNOR, inflating the popcount by $64-b$; subtracting $64-b/2$ cancels both the padding and the offset in one step without a bitmask, yielding $(2a-b)/2$ directly. Signed 12-bit accumulators sum these half-correlations across chunks (e.g., eight full chunks for 512 binary examples, or a final 62-example chunk for 510 ten-class examples), and doubling recovers the raw correlations $R_{ij}$ (fields $mR_{0i}$, couplings $-R_{ij}$).

\textbf{Sharing across classes.} In $K$-class one-vs-rest training, all $K$ objectives from one subset share the same couplings $J_{ij}=-(A^\top A)_{ij}$ ($i<j$) and differ only in their class fields $mA^\top y_c$. The lanes compute $J$ once per subset alongside all $K$ field rows and keep $J$ in a shared buffer (Fig.~\ref{fig:arch-flow}), eliminating $K-1$ feature-correlation passes. The subset itself holds no context; each class objective acquires the next free context upon conversion, and the shared totals advance to the next subset only after all $K$ classes have been converted, while double buffering holds incoming examples.

\subsection{Coefficient Converter}
\label{sec:converter}
The converter maps raw correlations to chip levels (Fig.~\ref{fig:lanes}b). It first selects $\mathit{num}$ and $s$ from the peak magnitude (Section~\ref{sec:rounding}), then computes $u=|x|\,\mathit{num}$ in a four-stage shift-and-add pipeline and splits $u$ at bit $s$ into its integer part (upper bits) and fractional remainder (low $s$ bits).

Nearest rounding increments the integer part when the remainder is at least half a level. Stochastic rounding increments it whenever a random $s$-bit value from parallel 63-bit LFSRs (Table~\ref{tab:arch-params}) falls below the remainder, supporting shifts up to $s\le12$ ($M\le 14{,}847$). Increments at magnitude 14 saturate at 14, and any out-of-range value raises an error flag to halt the pipeline (never triggered in our experiments). Finally, each rounded coefficient $q\in[-14,14]$ is split as evenly as possible across its two symmetric cells in the $46\times46$ chip array (each in $[-7,7]$) so they sum back to $q$. In the Fig.~\ref{fig:lanes}b example ($M=1{,}000$, $\mathit{num}=7$, $s=9$), $x=-340$ scales to $u=2{,}380$ (integer part 4, remainder 332); because the LFSR draw $U=150$ is below 332, the magnitude rounds up to 5, which after sign restoration gives $-5$ and splits into $-2$ and $-3$.

For ten-class training, the converter pairs the shared couplings with each class's fields before rounding. Across all tested lane counts, reuse modes, and multi-class sequences, the hardware output matches the software reference model bit for bit.

\section{Evaluation}
\label{sec:evaluation}
The evaluation asks three questions. Is the chip's precision enough for training once coefficients are rounded stochastically and the models vote (Section~\ref{sec:worth})? How fast and how efficiently does the board train compared with software and with host-supplied objectives (Section~\ref{sec:board})? What does the FPGA need to keep up with the chip (Section~\ref{sec:impl})?

\subsection{Experimental Setup}
\label{sec:setup}
\textbf{Platform.} All chip results come from the fabricated COBIFIVE chip in TSMC 28~nm CMOS~\cite{kim2026cobifive}, with five cores running 19-$\mu$s solves at 0.024~W per core~\cite{kim2026cobifive}. The companion FPGA is a Xilinx Artix-7 xc7a35t clocked at 200~MHz on a Peripheral Component Interconnect Express (PCIe) evaluation board, configured by default with 23 lanes, double buffering, and six request contexts (resources from post-implementation reports). Software baselines and host supply run on a six-core Intel Core i5-11500 central processing unit (CPU) with 12 threads (nominal 2.70~GHz), compiled with \texttt{gcc -O3 -march=native -fopenmp}.

\textbf{Time and energy.} Training time runs from the first on-board sample to the last returned model, including pipeline startup, after offline feature extraction, data loading, and $m$ selection (Section~\ref{sec:board} also reports total time including initial data loading). Board energy multiplies training time by the measured average board power during training (0.344~W binary; 0.299~W ten-class), capturing both the FPGA and the chip. CPU energy is package energy above idle from Running Average Power Limit (RAPL) counters (idle baselines: 6.1~W over five-second windows for objective preparation; 7.4~W over full runs for STE).

\textbf{Datasets and splits.} We evaluate four binary tasks, MNIST 3 vs.\ 5 and 4 vs.\ 9~\cite{lecun1998gradient} and Fashion-MNIST 0 vs.\ 6 (T-shirt vs.\ shirt) and 2 vs.\ 4 (pullover vs.\ coat)~\cite{xiao2017fashion}, plus ten-class MNIST and Fashion-MNIST. Each binary task trains on 2,000 images and tests on 3,000 held-out images from the official training split, with separate images reserved for tuning (the official test split plus 3,000 other training images). Ten-class tasks train on 500 images per class and test on the 10,000 official MNIST test images or 5,000 held-out Fashion-MNIST images (500 per class). All settings are fixed before chip runs, with held-out test labels untouched until final evaluation.

\textbf{Feature extraction.} Images pass through 1,024 random $5\times5$ zero-mean Gaussian filters and $4\times4$ max-pooling over $6\times6$ regions and are then binarized at each feature's training median. After dropping near-constant features ($\ge90\%$ identical on training data), candidates are ranked by label correlation magnitude (summed across classes for ten-class tasks) and greedily filtered to 45 binary features by skipping any candidate whose correlation with an already-kept feature exceeds $0.4\times$ the training size ($0.5\times$ on Fashion-MNIST 0 vs.\ 6 to retain enough candidates).

\textbf{Ensemble protocol and $m$ selection.} Each run trains 96 voting models on fixed-seed subsets drawn without replacement (256 examples per class for binary tasks; 51 per class for ten-class tasks), and accuracy is averaged over five 96-model \emph{sequences}. Ten-class inference sums $\mathbf{a}^\top \mathbf{s}_c$ across each class's 96 models and picks the largest sum. Out-of-bag voting accuracy selects the score scale $m$ separately per task and rounding mode; every selected $m$ is a power of two supported by the FPGA (listed in Table~\ref{tab:acc}).

\textbf{Software baselines.} All binary-weight baselines train $\pm1$ weights on the same features, subsets, and voting protocol: straight-through estimator (STE)~\cite{bengio2013estimating,hubara2016binarized} with learned scale, logistic loss, and full-batch Adam~\cite{kingma2015adam}; post-training quantization (PTQ) of logistic regression with refitted scale and bias~\cite{nagel2021white}; binarized logistic regression (Binarized LR in Table~\ref{tab:acc}, using weight signs); and the coupling-free sign rule. Baseline hyperparameters (STE learning rate, step count, and initialization; regularization strengths) are tuned on the development split by cross-validation or out-of-bag accuracy. Two references bound solver and precision loss: software simulated annealing with restarts~\cite{kirkpatrick1983optimization} on the same rounded objectives, and real-valued logistic regression (Real-valued LR).

\subsection{Is Low Precision Enough for Training?}
\label{sec:worth}
Table~\ref{tab:acc} compares chip-trained models against software baselines across all six tasks. Three findings stand out on the binary benchmarks.

First, stochastic rounding consistently outperforms nearest rounding, adding 1.1 to 1.8 percentage points across all four binary tasks. Because nearest rounding collapses most couplings onto one or two levels (Section~\ref{sec:scale}), its accuracy falls close to the coupling-free sign rule.

Second, the physical solver introduces minimal loss. Software simulated annealing on the same rounded objectives matches the chip on two tasks and leads by at most 0.8 points on the other two, showing that the remaining gap comes from the rounded quadratic objective rather than the chip's solver.

Third, chip-trained ensembles match standard binary-weight software training. Across all four binary tasks, \system{} stays within 0.9 points of STE (beating it on MNIST 4 vs.\ 9) and matches or exceeds both PTQ and binarized logistic regression. Real-valued logistic regression remains 0.7 to 1.7 points ahead, reflecting the inherent cost of $\pm1$ weights on these features.

\begin{table*}[t]
\centering
\caption{Held-Out Accuracy (\%) of 96-Model Voting Across Binary and Ten-Class Tasks}
\label{tab:acc}
\small
\setlength{\tabcolsep}{6pt}
\setlength{\extrarowheight}{2pt}
\begin{tabular}{@{}lrrrrrr@{}}
\hline
& \multicolumn{2}{c}{Binary MNIST} & \multicolumn{2}{c}{Binary Fashion-MNIST} & \multicolumn{2}{c}{Ten-Class (One-vs-Rest)}\\
\cline{2-3}\cline{4-5}\cline{6-7}
Model & 3 vs.\ 5 & 4 vs.\ 9 & 0 vs.\ 6 & 2 vs.\ 4 & MNIST & Fashion-MNIST\\
\hline
Chip, stochastic & $95.1{\pm}0.30$ & $95.9{\pm}0.13$ & $83.1{\pm}0.46$ & $82.3{\pm}0.23$ & $88.0{\pm}0.15$ & $71.3{\pm}0.25$\\
Chip, nearest & $93.7{\pm}0.47$ & $94.1{\pm}0.54$ & $82.0{\pm}0.15$ & $80.5{\pm}0.10$ & $87.4{\pm}0.18$ & $71.4{\pm}0.35$\\
\hline
Software annealing & $95.9{\pm}0.24$ & $95.9{\pm}0.15$ & $83.5{\pm}0.15$ & $82.3{\pm}0.30$ & $88.1$ & $71.4$\\
STE & $95.9{\pm}0.11$ & $95.5{\pm}0.10$ & $84.0{\pm}0.15$ & $82.8{\pm}0.10$ & $84.9^{\dagger}$ & $67.3^{\dagger}$\\
PTQ & $94.6{\pm}0.13$ & $94.3{\pm}0.07$ & $83.0{\pm}0.35$ & $82.0{\pm}0.24$ & $89.6{\pm}0.10$ & $72.6{\pm}0.10$\\
Binarized LR & $94.4{\pm}0.08$ & $94.5{\pm}0.06$ & $83.0{\pm}0.40$ & $82.2{\pm}0.22$ & $86.4{\pm}0.14$ & $67.8{\pm}0.53$\\
Sign rule & $93.9{\pm}0.00$ & $94.2{\pm}0.00$ & $81.6{\pm}0.00$ & $79.8{\pm}0.00$ & $85.4$ & $68.0$\\
Real-valued LR & $96.8{\pm}0.12$ & $96.6{\pm}0.04$ & $83.8{\pm}0.21$ & $83.1{\pm}0.09$ & $91.3$ & $75.4$\\
\hline
\end{tabular}
\par\vspace{4pt}\parbox{\textwidth}{\footnotesize Binary tasks use 3,000 test images; ten-class tasks use 10,000 (MNIST) and 5,000 (Fashion-MNIST) test images; $\pm$ entries report mean $\pm$ sample SD over five 96-model sequences. Selected $m$ (stochastic/nearest): 8/4 on binary MNIST, 8/16 on Fashion-MNIST 0 vs.\ 6, 16/16 on 2 vs.\ 4, 16/8 on ten-class MNIST, and 8/8 on ten-class Fashion-MNIST (searched over $\{1,2,4,8,16\}$ on Fashion-MNIST and ten-class tasks, and up to 32 with intermediate steps on binary MNIST). $^{\dagger}$Ten-class STE trains one binary model per class on the full training set without 96-model voting (STE with a learned bias reaches 86.7\% on MNIST and 70.1\% on Fashion-MNIST).}
\end{table*}

\textbf{Where the gain comes from.} Software ablations on MNIST change one component of rounding at a time under the same subsets, $m=8$, and annealing solver (Table~\ref{tab:ablation}). The couplings carry the gain: rounding only the couplings to the nearest level drops accuracy below the sign rule, whereas rounding only the fields has a negligible effect. Replacing couplings with random $\pm1$ values hurts as much as removing them, confirming that the improvement comes from preserved coupling structure rather than injected noise. Moreover, stochastic rounding with voting matches unrounded software objectives within 0.6 points (and slightly exceeds them on 4 vs.\ 9), recovering the precision lost in individual objectives.

\begin{table}[t]
\centering
\caption{Accuracy Change (Points) in Software Ablations}
\label{tab:ablation}
\small\setlength{\tabcolsep}{2pt}
\setlength{\extrarowheight}{2pt}
\begin{tabular}{lrr}
\hline
Change from full stochastic rounding & 3 vs.\ 5 & 4 vs.\ 9\\
\hline
No rounding & $+0.36{\pm}0.28$ & $-0.54{\pm}0.27$\\
Stochastic fields, nearest couplings & $-2.82{\pm}0.28$ & $-1.72{\pm}0.28$\\
Nearest fields, stochastic couplings & $-0.23{\pm}0.18$ & $-0.03{\pm}0.17$\\
Unrounded fields, random couplings & $-2.08{\pm}0.14$ & $-1.44{\pm}0.13$\\
Fields only (sign rule) & $-2.12{\pm}0.13$ & $-1.45{\pm}0.12$\\
\hline
\end{tabular}
\par\vspace{4pt}\parbox{\columnwidth}{\footnotesize All rows use identical subsets, $m=8$, 96-model voting, and the same annealing solver, and are scored on the 3,000 development training images. Values are the mean $\pm$ sample standard deviation of the per-sequence change over five sequences. Random couplings are $\pm1$ with random signs, at the density of the stochastically rounded couplings (45\% nonzero).}
\end{table}

\textbf{Number of voting models.} Voting fewer models trades accuracy smoothly for proportionally lower training time and energy. A single stochastically rounded draw introduces noticeable rounding noise (trailing nearest rounding on one model), so stochastic rounding is designed to pair with voting. Across all four binary tasks, stochastic rounding surpasses nearest rounding once 16 models vote, and 32 models already stay within 0.5 points of the full 96-model vote.

\textbf{Ten classes.} On ten-class one-vs-rest classification (Table~\ref{tab:acc}), both rounding modes still outperform the coupling-free sign rule by 2.0 to 3.4 points, and the chip tracks software annealing within 0.2 points. However, stochastic rounding yields a smaller gain on MNIST and matches nearest rounding within one standard deviation on Fashion-MNIST. The reason is structural: nearest rounding already retains 29\% (MNIST) and 37\% (Fashion-MNIST) of ten-class couplings at two or more levels, compared with only 5\%--6\% on binary MNIST, leaving less collapsed information for stochastic rounding to recover. Under the same 96-model voting protocol, \system{} outperforms binarized logistic regression by 1.6 to 3.5 points (and exceeds single-model full-set STE), while trailing voted PTQ (by 1.3 to 1.6 points) and real-valued multinomial logistic regression. Because software annealing trails voted PTQ by a nearly identical margin, that gap stems from PTQ's refitted real-valued per-class scale and bias under logistic loss rather than hardware error.

\begin{figure*}[t]
\centering
\includegraphics[width=\textwidth]{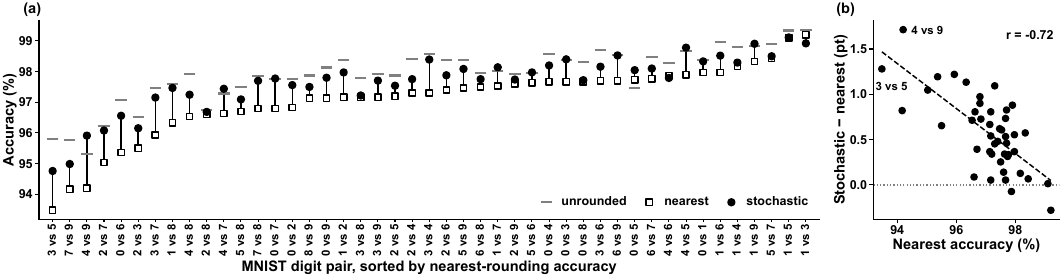}
\caption{Chip training on all 45 MNIST digit pairs, with 96 voting models per pair. (a) Accuracy of each pair. (b) Harder pairs gain more from stochastic rounding.}
\label{fig:pairs}
\end{figure*}

\textbf{Harder tasks gain more.} Across all 45 MNIST digit pairs on the chip (Fig.~\ref{fig:pairs}), stochastic rounding improves the 96-model vote on 43 of 45 pairs, adding 0.6 points on average and coming within 0.3 points of unrounded software training. The gain correlates strongly with task difficulty (Pearson $r=-0.72$ against nearest rounding accuracy): the hardest pairs below 96\% (including 3 vs.\ 5 and 4 vs.\ 9) gain 0.7 to 1.7 points, whereas easy pairs above 99\% stay within 0.3 points. Each pair follows the Section~\ref{sec:setup} split and voting protocol with $m\in\{2,4,8,16\}$ selected directly on the development split (shifting MNIST 3 vs.\ 5 slightly to 94.8\% vs.\ 95.1\% in Table~\ref{tab:acc}).

Overall, the chip's 29 levels suffice to train binary classifiers within one point of software STE once couplings are rounded stochastically and models vote.

\subsection{Training Speed and Energy on Silicon}
\label{sec:board}
\textbf{Against software training.} Once pre-extracted features are loaded on board, \system{} trains 96 binary models on the five chip cores in 0.544~ms using 0.19~mJ of total board energy (2.0~$\mu$J per model). Compared against parallel six-core CPU STE on the same subsets (Table~\ref{tab:ste-speed}), the board is over 900$\times$ faster and uses at least $2.4\times10^5$ times less energy at the accuracy in Table~\ref{tab:acc}. STE runs noticeably slower on 4 vs.\ 9 than on 3 vs.\ 5 because its selected configuration initializes weights with cross-validated logistic regression (7.1~s of the 7.4~s single-thread time), whereas 3 vs.\ 5 starts from random weights. All STE timings execute optimized double-precision C matching the reference weights and exclude hyperparameter-search time in STE's favor.

\begin{table}[t]
\centering
\caption{Measured 96-Model Training Time and Energy: \system{} vs.\ STE}
\label{tab:ste-speed}
\small\setlength{\tabcolsep}{4pt}
\setlength{\extrarowheight}{2pt}
\begin{tabular}{lrr}
\hline
Platform / task & Time & Energy\\
\hline
\system{} (5 cores, board total) & 0.544~ms & 0.19~mJ\\
\hline
STE, 6 CPU cores (MNIST 3 vs.\ 5) & 0.50~s & 45~J\\
STE, 6 CPU cores (MNIST 4 vs.\ 9) & 1.42~s & 157~J\\
STE, 1 CPU thread (MNIST 3 vs.\ 5) & 2.6~s & 72~J\\
STE, 1 CPU thread (MNIST 4 vs.\ 9) & 7.4~s & 242~J\\
\hline
\end{tabular}
\par\vspace{4pt}\parbox{\columnwidth}{\footnotesize STE runs its selected settings (learning rate 0.03; best of three 300-step runs on 3 vs.\ 5; 100 steps after scikit-learn \texttt{LogisticRegressionCV} with L-BFGS, 12 regularization strengths, and five-fold cross-validation on 4 vs.\ 9) in double-precision C (\texttt{gcc -O3 -march=native}), excluding hyperparameter-search time. \system{} uses 2.0~$\mu$J per model.}
\end{table}

\textbf{Against host-supplied objectives.} Keeping the same chip and moving only objective preparation to the host isolates the benefit of on-board generation (Table~\ref{tab:host}). Including initial training-set loading (0.088~ms), \system{} finishes a 96-model batch in 0.632~ms. Precomputing objectives on the CPU before replaying them is more than twice as slow because chip execution stalls until CPU preparation finishes. Objective streaming overlaps CPU work with solving, but the PCIe programmed input/output (PIO) host link still limits delivery to one objective every 8.14~$\mu$s, leaving the cores idle between solves (Fig.~\ref{fig:timeline}). On-board preparation cuts total batch time by 22\% over the fastest host streaming setup while avoiding CPU preparation energy, which at its most efficient AVX-512 setting (12 threads, 0.47~$\mu$s per objective) still consumes 27.42~$\mu$J per objective, about 14$\times$ the board's energy per model.

\begin{table}[t]
\centering
\caption{Measured 96-Model Batch Time by Objective Source}
\label{tab:host}
\small\setlength{\tabcolsep}{4pt}
\setlength{\extrarowheight}{2pt}
\begin{tabular}{lr}
\hline
Objective source & Total time (ms)\\
\hline
Replay, scalar, 1 / 12 threads & 2.551 / 1.549\\
Replay, AVX-512, 1 / 12 threads & 1.495 / 1.352\\
Streaming, scalar, 1 thread & 1.257\\
Streaming, other tested configurations & 0.808\\
\system{}, 23 lanes, double buffer & 0.632\\
\hline
\end{tabular}
\par\vspace{4pt}\parbox{\columnwidth}{\footnotesize Times include the initial loading of the training set and, for replay, CPU precomputation.}
\end{table}

\textbf{Distance from ideal supply.} To see what a faster host link, such as PCIe direct memory access (DMA), could achieve, we simulate the measured chip schedule under ideal always-available objectives (Table~\ref{tab:multichip}). On one chip, \system{} finishes within 0.7\% of ideal supply (0.544~ms vs.\ 0.540~ms); even a zero-delay DMA host merely approaches the same write-bus bound while still paying CPU preparation energy (about 14$\times$ the whole board's energy per model), leaving less than 0.7\% speed headroom on a single chip.

\textbf{More chips.} Each chip has its own write bus, so more chips train more models in parallel. With one 23-lane pipeline per chip (assuming a preloaded training set reused across batches), four chips finish in a simulated 0.155~ms, 3.5$\times$ faster than one chip and within 2.0\% of ideal supply. A single pipeline shared by four chips cannot keep up and takes 0.455~ms. The four-chip design routes at 200~MHz on a larger Artix-7 (XC7A200T) using 55,191 pipeline LUTs, while the host link stays at an extrapolated 0.808~ms regardless of the chip count.

\begin{table}[t]
\centering
\caption{96-Model Run Time for One and Four Chips}
\label{tab:multichip}
\small\setlength{\tabcolsep}{4pt}
\setlength{\extrarowheight}{2pt}
\begin{tabular}{lrr}
\hline
Objective supply & 1 chip (ms) & 4 chips (ms)\\
\hline
Host streaming, AVX-512 & 0.808 & 0.808\\
Ideal supply & 0.540 & 0.152\\
\system{}, one shared pipeline & 0.544 & 0.455\\
\system{}, one pipeline per chip & 0.544 & 0.155\\
\hline
\end{tabular}
\par\vspace{4pt}\parbox{\columnwidth}{\footnotesize One-chip rows for the host and \system{} are measured. Four-chip rows are extrapolated for the host and simulated for \system{}. Ideal supply is simulated.}
\end{table}

In summary, on-board preparation matches ideal supply within 0.7\% on one chip, avoids the host-link bottleneck, and scales across multiple chips.

\subsection{FPGA Resources}
\label{sec:impl}
\begin{figure*}[t]
\centering
\includegraphics[width=\textwidth]{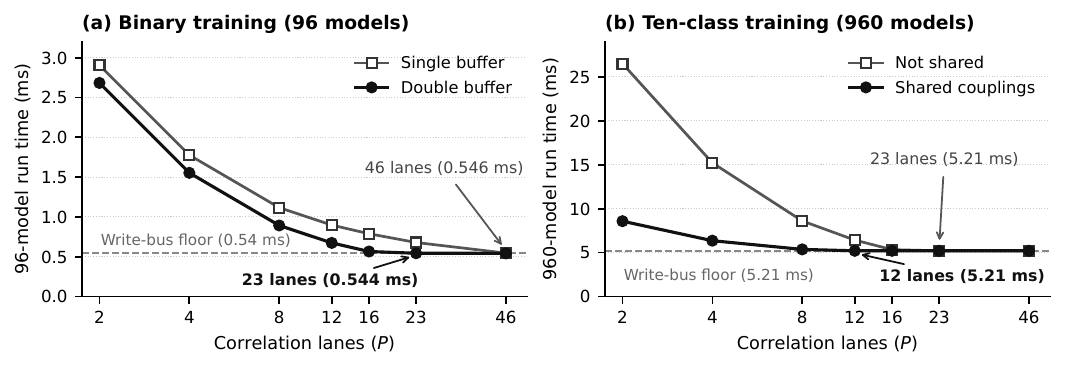}
\caption{Measured training time versus correlation lane count $P$ on the five physical chip cores. (a) Binary 96-model batch time: double buffering reaches the 0.54-ms write-bus floor at 23 lanes instead of 46. (b) Ten-class 960-model sequence time (all double-buffered): sharing couplings across classes reaches the 5.21-ms floor at 12 lanes instead of 23. Beyond each knee, extra lanes add no speedup.}
\label{fig:lane-scaling}
\end{figure*}

\textbf{Lanes and double buffering.} Fig.~\ref{fig:lane-scaling}a shows how measured batch time scales with correlation lane count. More lanes shorten correlation computation, and double buffering hides chunk loading. Once preparation outpaces the chip's 5.4-$\mu$s write interval (4.46~$\mu$s per objective at 23 double-buffered lanes vs.\ 5.34~$\mu$s at 46 single-buffered lanes, timed with a one-cycle dummy chip response), adding lanes yields no further speedup. Double buffering thus halves the required lane count from 46 to 23 for the same 0.54-ms batch.

Halving the lane count saves 11\% of pipeline LUTs, and the complete binary deployment fits in 69\% of the xc7a35t's LUTs with no DSP blocks in preparation (Table~\ref{tab:impl}). Because the FPGA generates objectives on the fly, on-chip memory stores only the training set, regardless of ensemble size; storing precomputed objectives instead would take 14--23 RAMB36 blocks for 96 models and 135--221 blocks for 960, exceeding the device's 50 blocks.

\begin{table}[t]
\centering
\caption{FPGA Resources on the xc7a35t at 200~MHz}
\label{tab:impl}
\small\setlength{\tabcolsep}{2.5pt}
\setlength{\extrarowheight}{2pt}
\begin{tabular}{rrlrrlr}
\hline
Lanes & Buffer & Reuse & LUT & FF & R36/R18 & DSP\\
\hline
\multicolumn{7}{l}{\emph{Preparation and request pipeline}}\\
46 & S & Off & 15,520 & 11,294 & 6/0 & 0\\
23 & D & Off & 13,796 & 14,063 & 6/0 & 0\\
12 & D & On & 6,892 & 11,892 & 6/12 & 0\\
\hline
\multicolumn{7}{l}{\emph{Complete deployment}}\\
23 & D & Off & 14,314 & 14,075 & 13/1 & 2\\
12 & D & On & 7,432 & 11,971 & 26/15 & 2\\
\hline
\end{tabular}
\par\vspace{4pt}\parbox{\columnwidth}{\footnotesize Complete deployments include training-set storage and sampling. S/D: single/double buffering. R36/R18: RAMB36/RAMB18 blocks.}
\end{table}

\textbf{Sharing correlations across classes.} In ten-class training, sharing couplings across the ten one-vs-rest objectives of each subset halves the lane requirement again, reaching the 5.21-ms write-bus floor at 12 lanes instead of 23 (Fig.~\ref{fig:lane-scaling}b); beyond each knee, extra lanes and sharing provide no further speedup because the chip write bus saturates. Cutting the pipeline to 12 lanes halves pipeline LUTs at the cost of 12 RAMB18 blocks, fitting the complete deployment in 36\% of the FPGA's LUTs and 67\% of its BRAM (Table~\ref{tab:impl}). One 96-subset sequence trains 960 class models in 5.21~ms (34\% faster than host streaming at 7.84~ms) at 1.6~$\mu$J per class model.

Taken together, a low-end FPGA keeps all five cores busy using 69\% of its LUTs (or 36\% with shared correlations), with double buffering and correlation sharing each halving the required lane count.

\section{Conclusion}
\label{sec:discussion}
Ising chips have so far been used mainly for combinatorial optimization. \system{} shows that a CMOS coupled-oscillator Ising chip can also train machine-learning models, and that its low coefficient precision, a deliberate choice that keeps every coupler small, is enough for training. Combining stochastic coefficient rounding with voting across models trained on different subsets recovers the information that nearest rounding loses in the couplings. On four binary tasks, 96 chip-trained models come within 0.9 points of software STE. Because every model needs its own objective, \system{} prepares objectives on an FPGA next to the chip, which keeps the five cores nearly fully utilized without a host in the loop. Training takes 0.544~ms and 2.0~$\mu$J per model, over 900$\times$ faster than STE on six CPU cores with five orders of magnitude less energy. These figures cover training the binary weights once pre-extracted features are loaded on board.

\textbf{Scope and future directions.} \system{} demonstrates on-board training for 45-weight binary linear classifiers, matching one weight to each spin of a chip core. Scaling to larger models can combine larger Ising cores with problem decomposition~\cite{yin2026fpgaasic}, with additional correlation lanes absorbing the quadratic growth in pairwise correlations and external memory feeding the same sampler for larger training sets. On ten-class tasks, where nearest rounding already preserves more coupling levels, stochastic rounding provides smaller gains than on binary tasks. In multi-chip deployments, each chip uses its own write bus and replicated pipeline; the four-chip throughput is simulated from the measured chip schedule alongside a 200-MHz XC7A200T routed implementation because the evaluation board's FPGA holds one pipeline. Integrating feature extraction, feature selection, $m$ selection, and on-board Hamiltonian energy verification (to catch rare readback mismatches in standalone operation) into FPGA logic provides a direct path to fully standalone operation. Finally, while voting scales inference cost with model count, 32 models already stay within 0.5 points of 96, allowing accuracy and inference cost to be traded smoothly.

\section*{Relation to Prior Publication}
The COBIFIVE chip and the quad-chip PCIe card with its on-board FPGA were previously reported in~\cite{kim2026cobifive}, which describes the chip design and evaluates it on combinatorial optimization problems. That paper does not address machine-learning training. This paper uses the same hardware and adds (1) training of binary-weight classifiers on the chip, (2) stochastic coefficient rounding with ensemble voting to work within the chip's 29 coefficient levels, (3) an FPGA pipeline that prepares each training objective on board, and (4) measurements of training accuracy, time, and energy. Section~\ref{sec:chip} summarizes the chip's operation from~\cite{kim2026cobifive} as background, not as a contribution.
\section*{Acknowledgment}
Portions of the analysis scripts used in Section~\ref{sec:evaluation} were written with assistance from a generative artificial intelligence (AI) tool (Claude, Anthropic) and verified by the authors.
\bibliographystyle{IEEEtran}
\bibliography{references}
\end{document}